\documentclass[aps,prl,nofootinbib,preprintnumbers,superscriptaddress,showpacs,showkeys,floatfix,amsmath,amssymb,amsfonts,twocolumn]{revtex4-2}
\usepackage{graphicx}
\usepackage{bm}
\usepackage{array}
\usepackage{multirow}
\usepackage{amsmath} 
\usepackage{amssymb}
\usepackage{amsfonts}
\usepackage{float}
\usepackage{dsfont}  
\usepackage{slashed}  
\usepackage{booktabs}
\usepackage{multirow} 
\usepackage{makecell}
\usepackage[sort&compress]{natbib}
\usepackage{ulem}
\usepackage{empheq}

\usepackage{color}
\usepackage{siunitx}
\usepackage[svgnames,x11names,table]{xcolor}
\usepackage[colorlinks=true,linkcolor=MediumBlue,citecolor=MediumBlue,urlcolor=MediumBlue]{hyperref}

\usepackage{appendix}

\newcommand{\gev}{\,\mathrm{GeV}}
\newcommand{\mev}{\,\mathrm{MeV}}

\newcommand{\tins}{t_{\text{ins}}}

\begin{document}
\title{Second moments of the nucleon helicity PDF from lattice QCD in the continuum limit}

\author{Constantia Alexandrou} 
\affiliation{Department of Physics, University of Cyprus, P.O. Box 20537, 1678 Nicosia, Cyprus}\affiliation{Computation-based Science and Technology Research Center, The Cyprus Institute, 20 Kavafi Str., Nicosia 2121, Cyprus}

\author{Simone Bacchio}
\affiliation{Computation-based Science and Technology Research Center, The Cyprus Institute, 20 Kavafi Str., Nicosia 2121, Cyprus}

\author{Priyajit Jana}
\affiliation{Department of Physics, University of Cyprus, P.O. Box 20537, 1678 Nicosia, Cyprus}
\affiliation{Computation-based Science and Technology Research Center, The Cyprus Institute, 20 Kavafi Str., Nicosia 2121, Cyprus}

\author{Giannis Koutsou}
\affiliation{Computation-based Science and Technology Research Center, The Cyprus Institute, 20 Kavafi Str., Nicosia 2121, Cyprus}

\author{Yan Li}
\affiliation{Computation-based Science and Technology Research Center, The Cyprus Institute, 20 Kavafi Str., Nicosia 2121, Cyprus}

\author{Gregoris Spanoudes}
\affiliation{Department of Physics, University of Cyprus, P.O. Box 20537, 1678 Nicosia, Cyprus}

\begin{abstract}
\par\vspace{0.3em}
{\centering\includegraphics[width=0.25\linewidth]{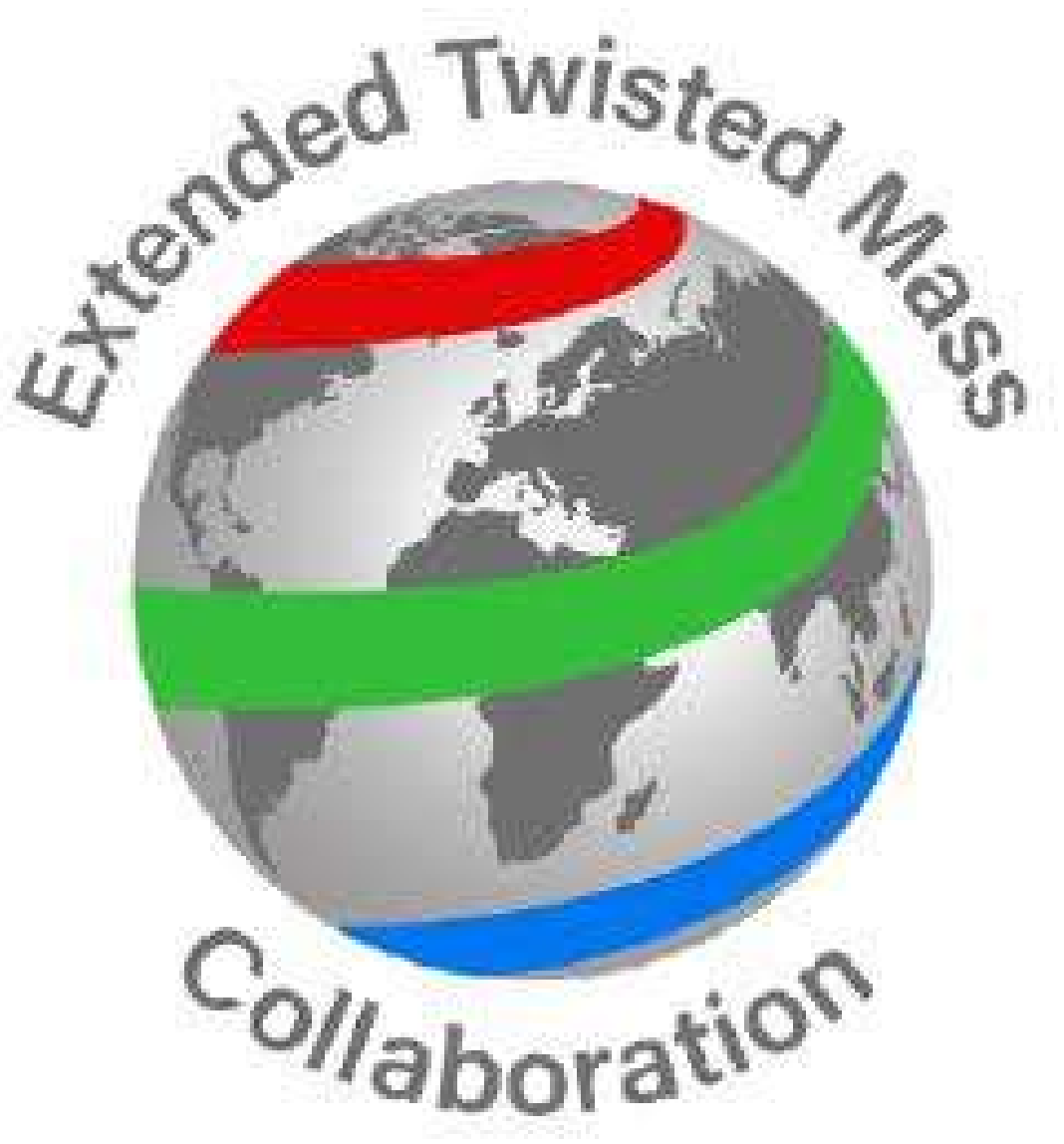}\par}
    We determine the second moments of the nucleon helicity parton distribution functions using the  lattice QCD framework. We use four twisted-mass fermion ensembles with the mass of the light isospin doublet, the strange and charm quarks tuned to approximately their physical values. The four ensembles have similar physical volume and lattice spacings of approximately $a=0.05 \,\text{fm}, 0.06 \,\text{fm}, 0.07 \,\text{fm}, 0.08 \,\text{fm}$, allowing for a continuum extrapolation directly at physical pion mass. We find for the isovector moment $\langle x \rangle_{\Delta u-\Delta d}=0.1874(80)(60)$, and isoscalar moment $\langle x\rangle_{\Delta u+\Delta d} = 0.1187(73)(50)$, in the $\overline{\rm MS}$ at 2~GeV, where the first error is statistical and the second systematic. The strange and charm moments are consistent with zero. We compare our results  with  recent phenomenological extractions.
\end{abstract}

\maketitle

\textit{Introduction.} 
The spin structure of the nucleon is encoded in the helicity-dependent parton distribution functions (PDFs), which describe the longitudinal polarization of quarks and antiquarks inside a polarized nucleon. Their Mellin moments provide scale-dependent measures of how the nucleon spin is distributed among its constituents. In particular, the $n$th helicity moment is related through the operator product expansion to the forward matrix element of a local twist-2 axial operator. The lowest moment gives the axial charge~\cite{Alexandrou:2026qxc}, while higher moments probe the longitudinal momentum dependence of the polarized parton distributions. Precise determinations of these moments are thus essential for connecting the nucleon long-distance structure to QCD and for constraining phenomenological extractions of helicity PDFs.

Experimentally, helicity PDFs are determined primarily from polarized deep-inelastic scattering, which provides sensitivity to the polarized quark distributions, complemented by polarized proton-proton collisions at RHIC, where measurements such as $W^\pm$ production provide important flavor separation. Measurements from COMPASS~\cite{Schill:2011ui,Kurek:2009zz} and Jefferson Lab have further constrained the polarized structure functions over a broad kinematic range. Global phenomenological analyses combine these and other data within QCD factorization to extract the $x$ dependence of the helicity PDFs and their moments~\cite{Cruz-Martinez:2025emo,Nocera:2014gva,Borsa:2024}. Despite significant progress, uncertainties remain sizeable, particularly for the sea-quark and gluon helicity distributions and in kinematic regions where experimental data are limited. The future Electron-Ion Collider (EIC) is expected to substantially improve these constraints by providing precise measurements of polarized structure functions over an extended range in $x$ and $Q^2$~\cite{Aschenauer:2012em,Borsa:2020,AbdulKhalek:2021gbh}. 

Lattice QCD provides a first-principles framework for computing these matrix elements directly from the QCD path integral. However, reliable calculations of Mellin  moments require control of several systematic effects, including excited-state contamination, renormalization,  and discretization errors. In particular, many previous calculations have employed ensembles with heavier-than-physical light-quark masses, requiring an extrapolation to the physical point. This is especially relevant for nucleon structure observables, where  chiral extrapolation may introduce an uncontrolled systematic. Recent lattice calculations at the physical pion mass have substantially reduced this source of uncertainty, and direct studies of helicity PDFs and their moments have demonstrated the potential of physical-point simulations for precision nucleon-structure calculations~\cite{Alexandrou:2026soz,Rodekamp:2024xmp,Alexandrou:2020sml,Constantinou:2021kjo,Alexandrou:2017hac,Lin:2017snn}.

In this work, we determine the second helicity moments of the nucleon using lattice QCD simulations with quark masses tuned to approximately their physical values and at multiple lattice spacings.  The use of such ensembles allows us to perform the continuum extrapolation directly at the physical quark masses, avoiding the need for a chiral extrapolation. This provides, for the first time,  a clean determination of the continuum-limit moments and enables a controlled assessment of discretization effects. Details of the lattice setup and analysis, together with the helicity generalized form factors as a function of the momentum transfer, are presented in a companion, longer paper~\cite{alexandrou2026nucleonhelicitygeneralizedform}. Besides valence quark contributions, we compute sea quark contributions and renormalize non-perturbatively. The resulting moments provide a benchmark for phenomenological determinations of polarized PDFs and constitute an important step toward precision calculations of nucleon spin structure from first principles.

\textit{Matrix element.} To determine second Mellin moments of the  nucleon helicity we need to compute the nucleon matrix element  of the leading twist-2  axial operator 
\begin{equation}
    \mathcal{O}_{A}^{\mu \nu} = \bar{\psi}\gamma_5\gamma^{\{\mu}\overleftrightarrow{D}^{\nu\}}\psi,
    \label{eq:operator}
\end{equation}
where the curly bracket  denotes the symmetrization over the indices with trace subtraction and $\overleftrightarrow{D}_\mu$ is the symmetric covariant derivative defined as $(\overrightarrow{D}_\mu - \overleftarrow{D}_\mu)/2$.
The nucleon matrix element of this operator in the forward limit
gives the second moment of the helicity PDF, 
    \begin{equation}
        \langle x\rangle_{\Delta q}=\int_{-1}^1 \!\!\!dx \,x\, \Delta q(x)=\int_0^1 \!\!dx\, x \left(\Delta q(x)-\Delta \bar{q}(x)\right),
        \label{crossing}
    \end{equation}
  where we use  crossing symmetry to obtain the last term.

\textit{Lattice setup.}  The four twisted mass clover-improved fermion ensembles analyzed in this work use two mass degenerate up and down quarks, a strange and a charm quark $(N_f = 2+1+1)$ with quark masses tuned approximately to their physical values. The twisted-fermion action provides automatic $\mathcal{O}(a)$ improvement for physical observables. The simulation parameters and lattice spacings are given in Table~\ref{tab:Ensembles}, where the values are taken from Ref.~\cite{ExtendedTwistedMass:2026nbv}.
\begin{table}[!h]
\caption{Parameters for the four ensembles analyzed in this work. The first column gives the ensemble name, the second column the lattice volume, the third column the value of $\beta=6/g^2$ with $g$ the bare coupling constant, the fourth column the lattice spacing $a$, and the fifth and sixth columns the pion mass $m_\pi$ and the value of $m_\pi L$, respectively. All values are taken from Ref.~\cite{ExtendedTwistedMass:2026nbv}. }
\begin{tabular}{cccccc}
\hline\hline
Ensemble &
  $\left(\frac{L}{a}\right)^3\times \left(\frac{T}{a}\right)$ &
  $\beta$ &
  \begin{tabular}[c]{@{}c@{}}$a$\\ $[\text{fm}]$\end{tabular} &
  \begin{tabular}[c]{@{}c@{}}$m_\pi$\\ $[\text{MeV}]$\end{tabular} &
  $m_\pi L$ \\ \hline
\texttt{cB211.072.64} & $64^3 \times 128$  & 1.778 & 0.07968(13) & 140.2(2) & 3.62 \\
\texttt{cC211.060.80}  & $80^3 \times 160$  & 1.836 & 0.06801(10) & 136.7(2) & 3.78 \\
\texttt{cD211.054.96}  & $96^3 \times 192$  & 1.900 & 0.05690(13) & 140.8(2) & 3.90 \\
\texttt{cE211.044.112} & $112^3 \times 224$ & 1.960 & 0.048809(75) & 136.5(2) & 3.79 \\ \hline\hline
\end{tabular}
\label{tab:Ensembles}
\end{table}

To extract the nucleon matrix elements, we compute  two- and three-point correlation functions,
\begin{equation}
C(\Gamma_0;t_s,t_0)=\sum_{\vec{x_s}}\operatorname{Tr}\left[\Gamma_0\langle\chi_N(\vec{x_s}, t_s)\bar{\chi}_N(\vec{x_0},t_0)\rangle\right], 
\label{eq:two-point}
\end{equation}
and 
\begin{equation}
    \begin{split}
        C^{\mu \nu}(\Gamma_k; t_s,\tins,t_0)
        &=
        \sum_{\vec{x_s},\vec{x}_{\text{ins}}}
        \operatorname{Tr}\Big[
        \Gamma_k
        \Big\langle
        \chi_N(\vec{x_s},t_s)
        \mathcal{O}^{\mu\nu}(\vec{x}_{\text{ins}},t_{\text{ins}})\\
        &\qquad\qquad
        \bar{\chi}_N(\vec{x_0},t_0)
        \Big\rangle
        \Big].
    \end{split}
    \label{eq:three_point}
\end{equation}
where $\chi_N$ is the nucleon interpolating field, $\Gamma_0=(1+\gamma_0)/2$ the unpolarized projector, $\Gamma_k = i\,\gamma_5 \gamma_k\Gamma_0$ the  polarized projectors, and $t_0$, $\tins$ and $t_s$  the source, operator-insertion, and sink times, respectively. Without loss of generality we set $t_0=0$.
The desired matrix element is extracted from a ratio of three- and two-point functions,
\begin{equation}
        R^{\mu\nu}(\Gamma_k;t_s,\tins)=\frac{C^{\mu\nu}(\Gamma_k;t_s,\tins)}{C(\Gamma_0;t_s)} 
    \label{eq:ratio}
\end{equation}
which cancels the overlap factors between the interpolating field and the nucleon state. In the limit of large Euclidean time separations, $\tins$ and $t_s-\tins $, one can extract  the time independent ground state matrix element from the asympotic value of the ratio
\begin{equation}
    R^{\mu\nu}(\Gamma_k;t_s,\tins)\xrightarrow[\Delta E\, \tins \gg 1]{\Delta E (t_s-\tins)\gg 1} \Pi^{\mu\nu}(\Gamma_k).
    \label{eq:asymptotic}
\end{equation}

The nucleon three-point correlation function in Eq.~(\ref{eq:three_point}) receives contributions from both valence and sea quarks, which are related to the so-called connected and disconnected quark loop contributions. We compute both  using state-of-the-art techniques, as detailed in Ref.~\cite{alexandrou2026nucleonhelicitygeneralizedform}.  Because of  the negative sign of the antiquark distribution in Eq.~(\ref{crossing}),  we expect  disconnected quark-loop contributions to be suppressed. 
\begin{figure}[!ht]
    \centering
    \includegraphics[width=\linewidth]{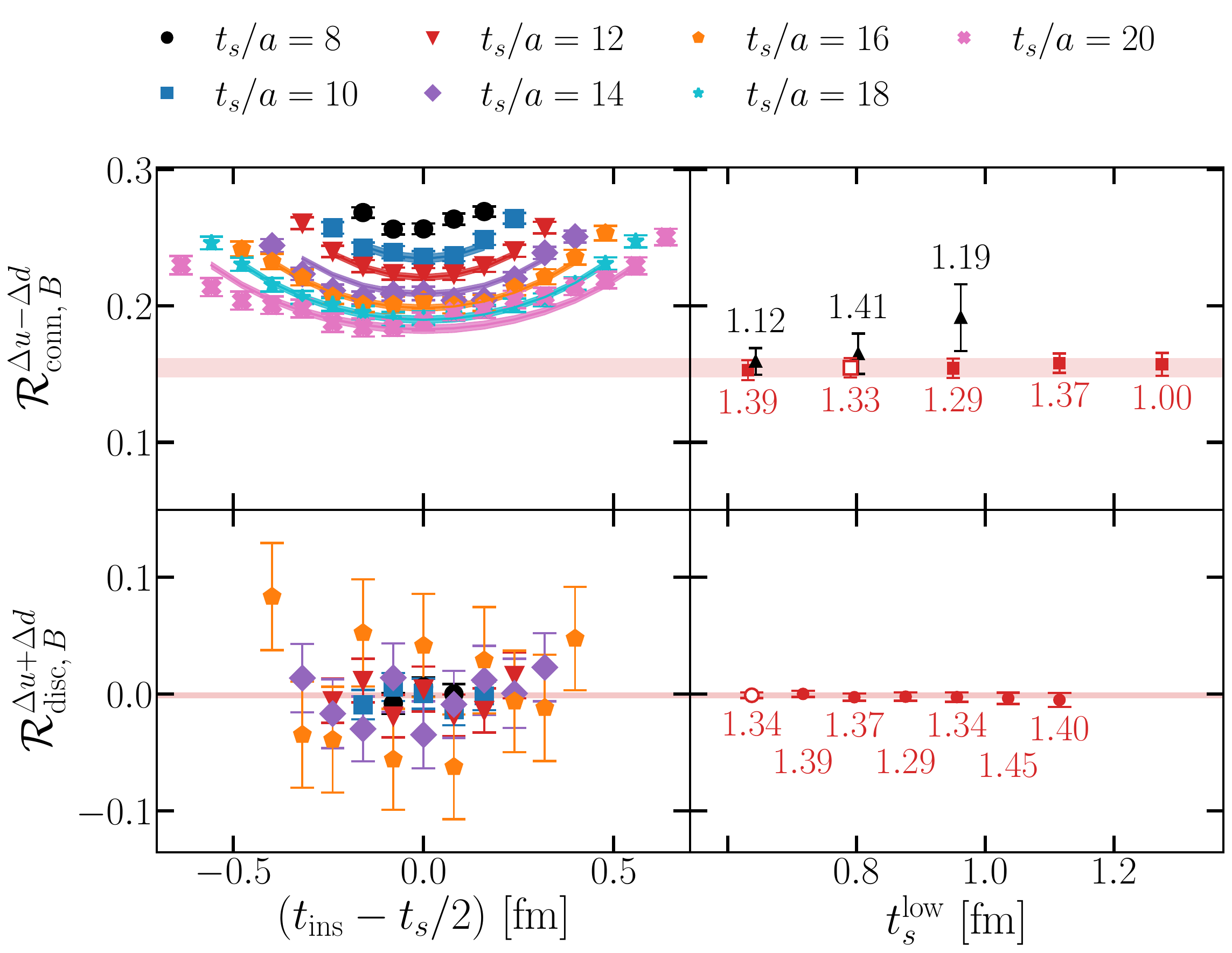}
    \caption{Representative fits for the bare connected isovector (top) and disconnected isoscalar (bottom) matrix elements for the \texttt{cB211.072.64} ensemble. The subscript \(B\) denotes bare matrix elements.
    The left panel shows the ratio of Eq.~\eqref{eq:ratio} as a function of the insertion times for different source-sink time separations, shifted by $t_s/2$. The right panels show the extracted matrix element as a function of the lowest source-sink separation $t_s^{\rm low}$, included in the fit. The connected contributions are obtained from two-state fits (red squares) with summation method results (black triangles) shown for comparison, while the disconnected contributions are obtained from the correlated constant fits (red circles). Open symbols indicate the selected values  and the red bands denote the corresponding statistical uncertainties.}
    \label{fig:fits_B}
\end{figure}

\textit{Extraction of matrix elements:}
The analysis of the connected and disconnected contributions are performed  separately.
In Fig~\ref{fig:fits_B}, we show a representative plot of the  bare ratio of Eq.~(\ref{eq:ratio}) for the isovector combination for which  disconnected contributions cancel.  As can be seen the ratio depends on both $t_s$ and $t_{\rm ins}$. We fit  the time-dependence using the spectral expansion of the two- and three-point functions  keeping the first excited state. We probe convergence by fitting simultaneously several vales of $t_s$ and varying the smaller value of $t_s$, $t_s^{\rm low}$, that we include in the fit.  As can be seen, the results are stable as a function of $t_s^{\rm low}$, indicating that within the statistical errors the ratio becomes time-independent  yielding   $\Pi^{\mu\nu}(\Gamma_k)$. In Fig~\ref{fig:fits_B}, we also show a representative  ratio constructed with the bare disconnected three-point function for the isoscalar channel. As can be seen, the disconnected ratio is consistent with zero for all values of $t_s$ and $t_{\rm ins}$. The same is observed for the purely disconnected strange and charm contributions. Since we observed no time-dependence within statistical errors, we fit  several values of $t_s$ to a constant varying $t_s^{\rm low}$ to probe convergence. Further details of the analysis are given in the companion paper~\cite{alexandrou2026nucleonhelicitygeneralizedform}. 
\begin{figure*}
    \centering
    \includegraphics[width=\linewidth]{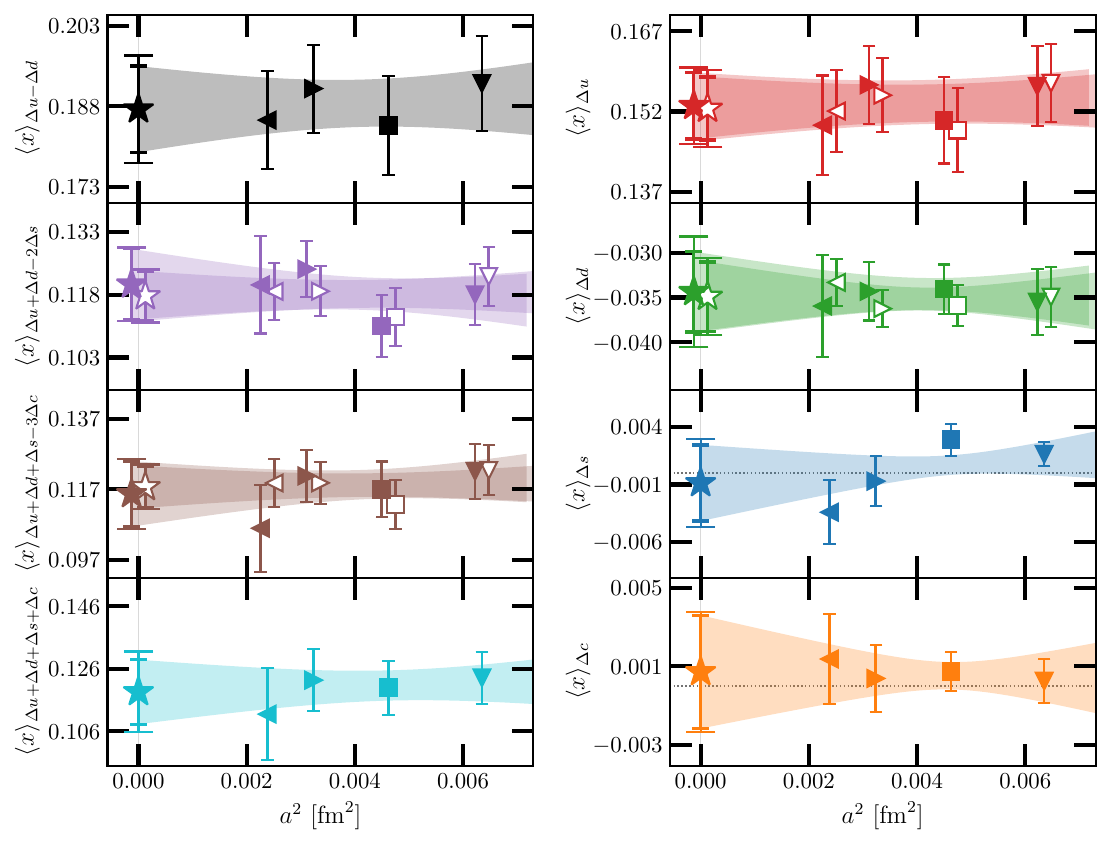}
    \caption{Results on the second helicity moments.  The first column shows the continuum extrapolations for the nonsinglet and singlet combinations, while the second column shows those for the four individual flavors. The stars at $a^2=0$ denote the continuum-extrapolated results with the statistical and systematic errors  added  in quadrature. For the singlet (left panel) and individual quark contributions (right panel), the open and filled symbols denote results with connected and connected plus disconnected contributions, respectively. The corresponding continuum-extrapolated bands are shown with the darker and lighter bands corresponding to excluding and including the disconnected  contributions, respectively. }
    \label{fig:continuum_forward}
\end{figure*}

Having identified the large time limit of the ratio, the second moment of the helicity PDF is obtained directly from 
\begin{equation}
    \Pi^{j0}(\Gamma_k)= -\frac{i m_N}{2}\delta_{jk}\langle x\rangle,
    \label{eq:helicity_matrix_element}
\end{equation}
where $j, k$ denote spatial indices.

\textit{Renormalization:} We renormalize the matrix elements of the axial-vector operator $\mathcal{O}^{\mu\nu}_A$ nonperturbatively in the RI$^\prime$-MOM scheme \cite{Martinelli:1994ty}, followed by a perturbative conversion to the $\overline{\rm MS}$ scheme at scale $\mu=2\gev$. We consider the flavor-nonsinglet combinations $\mathcal{O}^{\mu\nu}_{A, ns} \in \{(\mathcal{O}^{\mu\nu}_A)_{u-d}$, $(\mathcal{O}^{\mu\nu}_A)_{u+d-2s}$, $(\mathcal{O}^{\mu\nu}_A)_{u+d+s-3c}\}$, as well as the flavor-singlet  $\mathcal{O}^{\mu\nu}_{A, s} \equiv (\mathcal{O}^{\mu\nu}_A)_{u+d+s+c}$.  A detailed description of the computation of the renormalization factors is given in Ref.~\cite{alexandrou2026nucleonhelicitygeneralizedform}.

\textit{Continuum limit.}
Continuum results are obtained by extrapolating using constant and linear in $a^2$ fits, which are combined using model averaging based on the Akaike Information Criterion (AIC)~\cite{Jay:2020jkz,Neil:2022joj}. Both extrapolations use all four ensembles.
The continuum extrapolation of the moments are shown in Fig.~\ref{fig:continuum_forward}. As can be seen, the lattice spacing dependence is mild in all cases, justifying including a constant fit. We renormalize the flavor-singlet and nonsinglet combinations with their respective renormalization factors and subsequently perform the continuum extrapolation. We also perform continuum extrapolations neglecting the disconnected contributions, obtaining consistent results with those when the disconnected contributions are included but with smaller statistical uncertainties. When neglecting disconnected contributions, we renormalize with the non-singlet renormalization constants for both isovector and isoscalar, since   $\langle x\rangle_{u+d-2s}$ is non-singlet in the  SU(3) limit. The continuum limit for each flavor is also shown. For the strange and charm helicity moments, where we only have disconnected contributions, we extract a value that is consistent with zero. By the crossing symmetry of Eq.~(\ref{crossing}), this implies that the second moment of the strange and charm quark and antiquark are approximately equal and cancel.   We list the final results in Table~\ref{tab:final_result} when we take into account the disconnected contributions and when we neglect them. The first error is the statistical error that includes a model average over the linear in $a^2$ and constant continuum extrapolations, and the second is the systematic error from the determination of the ground-state matrix element arising from either using two-state fits to the ratio or the summation method, as discussed in Ref.~\cite{alexandrou2026nucleonhelicitygeneralizedform}.

The current computation is carried out using gauge ensembles of approximately the same spatial volume. In an earlier ETMC work~\cite{Alexandrou:2019ali} finite-volume effects were studied using two $N_f=2$ twisted mass ensembles of $Lm_\pi=2.98$ and $Lm_\pi =3.97$ with the light quark mass tuned to its physical value.  No volume dependence was observed within the similar-to-this-work statistical errors. Since the current work uses ensembles with  $Lm_\pi\gtrsim 3.6$, any finite-volume effects are expected to be smaller than the current statistical errors.

\begin{table}[h!]
  \centering
  \caption{Result for nucleon helicity moments  in the $\overline{\rm MS}$ scheme at $\mu=2\gev$. The first error combines the statistical uncertainty with the AIC model averaging uncertainty from the continuum extrapolation, while the second error is the systematic uncertainty associated with the excited state analysis; see Ref.~\cite{alexandrou2026nucleonhelicitygeneralizedform} for details. }
  \label{tab:final_result}
  \begin{ruledtabular}
  \begin{tabular}{lcc}
    & conn. only & conn.+disc \\ \hline
   $\langle x\rangle_{\Delta u-\Delta d}$ & $0.1874(80)(60)$ & \\
   $\langle x\rangle_{\Delta u+\Delta d}$ & $0.1177(59)(22)$& $0.1187(73)(50)$ \\ \hline
   $\langle x \rangle_{\Delta u}$ &  0.1526(59)(41)& $0.1531(62)(35)$\\
   $\langle x \rangle_{\Delta d}$ & -0.0349(39)(19) & $-0.0344(45)(43)$\\
   $\langle x \rangle_{\Delta s}$ & & $-0.0009(33)(19)$\\
   $\langle x \rangle_{\Delta c}$ & & $0.0007(29)(10)$\\
  \end{tabular}
  \end{ruledtabular}
\end{table}
\begin{figure*}[!ht]
    \centering
    \includegraphics[width = \textwidth]{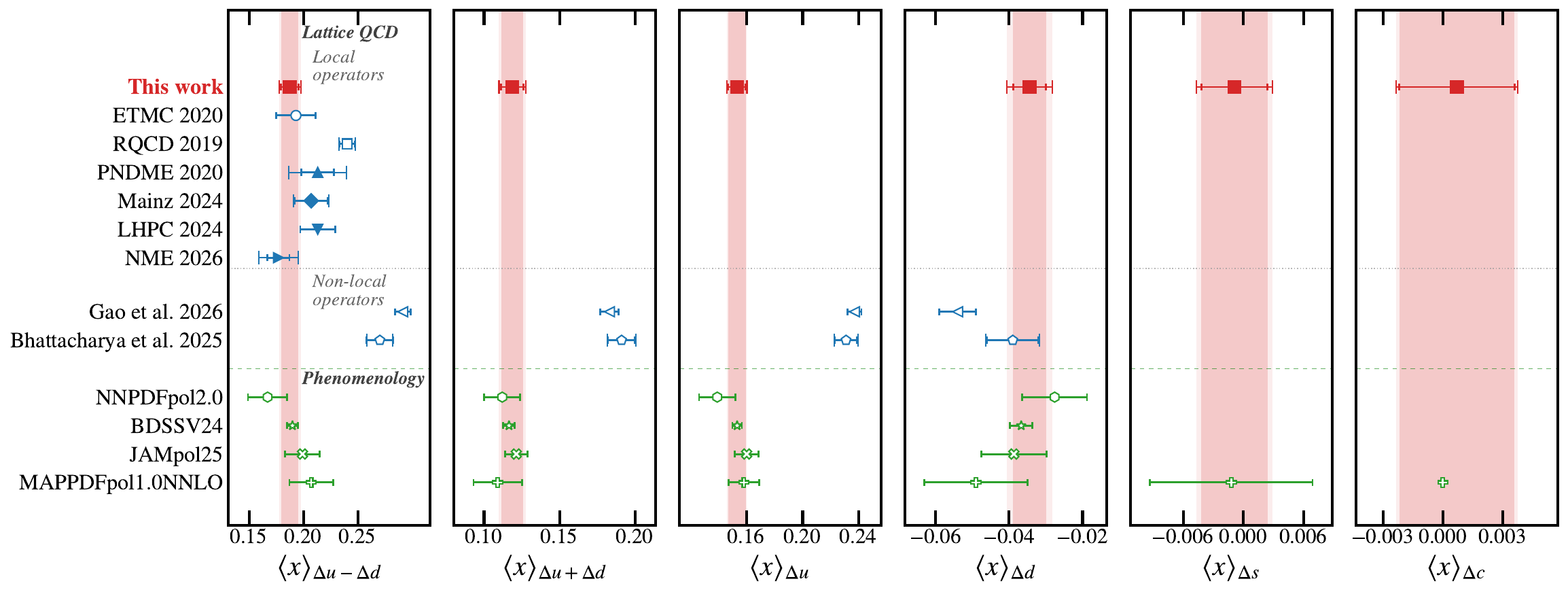}
    \caption{Results for the nucleon isovector and isoscalar moments, followed by the up-, down-, strange- and charm-quark contributions. The red filled square denotes our result. We group results into two categories: Lattice QCD calculations using local and non-local operators (blue symbols) from Refs.~\cite{Alexandrou:2019ali, Bali:2018zgl, Mondal:2020cmt, Djukanovic:2024krw, Rodekamp:2023wpe, Mondal:2026zok, Gao:2026wlz, Bhattacharya:2024wtg}, where filled symbols denote result with continuum extrapolation; and phenomenological results from NNPDFpol2.0~\cite{Cruz-Martinez:2025ahf}, BDSSV24~\cite{Borsa:2024mss}, JAMpol25~\cite{Cocuzza:2025qvf}, and MAPPDFpol1.0~\cite{Bertone:2024taw}.}
    \label{fig:comparison}
\end{figure*}

\paragraph{\it Comparison with other computations.}
In Fig.~\ref{fig:comparison}, we compare our results with other recent studies in lattice QCD, as well as with phenomenological extractions. In the case of the lattice QCD results, we distinguish between those determined using the local twist-2 operator like in this work and those which use non-local operators to define the helicity PDF and then extract its moments. 

All previous lattice QCD computations using local operators are done only for the isovector combination where the disconnected contributions cancel. When comparing the isovector results, we consider recent computations either using ensembles simulated with physical values of the pion mass or for which the results are extrapolated to the physical pion mass. 
This includes our previous result, which was obtained using only one of the four ensembles considered in this work at the coarsest lattice spacing, \texttt{cB211.072.64}. Our continuum extrapolated value is consistent with the one obtained using \texttt{cB211.072.64} but with smaller statistical error and a controlled continuum limit.
In what follows, the infinite volume extrapolation, when performed in some lattice QCD studies, is done by including a term proportional to $m_\pi^2 e^{-m_\pi L}/\sqrt{m_\pi L}$.  Below we provide some relevant information on the other lattice QCD studies that we compare with.

\begin{itemize} 

\item RQCD~\cite{Bali:2018zgl} used a single $N_f=2$ ensemble with $m_\pi=150~\mev$. They computed the isovector generalized form factors, then extrapolated to $Q^2=0$ to determine the helicity moment. 
\item The NME collaboration used thirteen $N_f=2+1$ Wilson-clover fermions with  lattice spacings covering the range $0.053<a<0.117$ and pion masses spanning from $135$~MeV   to $310 \mev$, with only one ensemble at physical pion mass~\cite{Mondal:2020ela,Mondal:2026zok}. They obtained the final results through a simultaneous chiral, continuum and infinite-volume extrapolation. Since neither the light nor the strange quark masses are fixed to their physical values, they performed an extrapolation in both the light and strange quark masses using the leading chiral perturbative correction; namely, they extrapolate linearly with   $m_\pi^2$  and ($m_K^2-m_\pi^2$), where $m_K$ is the kaon mass. Since their operators are not \(\mathcal{O}(a)\)-improved, they consider a linear extrapolation in   $a$, or $\alpha_s a$. They also assume the absence of the leading $a$-terms and fit linearly in $a^2$. Their final result is given as the model average of these three cases. Their infinite-volume-limit analysis shows that residual effects on ensembles with $Lm_\pi\approx3.8$, such as those used here, are below 3\%, confirming that no significant effect is expected within the current uncertainties.

\item The Mainz group~\cite{Djukanovic:2024krw} used fifteen \(N_f=2+1\) ensembles with clover-improved Wilson fermions, covering lattice spacings \(a=0.049\text{--}0.085\,\mathrm{fm}\) and pion masses \(m_\pi=130\text{--}360\,\mathrm{MeV}\) with one  ensemble with \(m_\pi=130\,\mathrm{MeV}\).
Their final values are obtained through a combined chiral,  continuum and infinite-volume extrapolation with the chiral dependence described using SU(2) baryon chiral perturbation theory.  The continuum limit is taken linearly in $a$ since their operators are unimproved. Their analysis shows that finite-size effects are fully compatible with zero within uncertainties.

\item The PNDME~\cite{Mondal:2020cmt} collaboration used a hybrid setup with nine $N_f=2+1+1$ MILC ensembles of staggered sea quarks
with lattice spacings $a=0.057-0.15~\text{fm}$ and pion masses $m_\pi=135-310~\mev$, including two ensembles at physical pion mass, and Wilson valence quarks with the light quark masses matched to the sea quark mass values. The results on the moments were obtained by performing a simultaneous chiral, continuum and infinite volume extrapolation. The chiral extrapolation was done linearly in $m_\pi^2$ and the continuum linearly in $a$.
 \item LHPC~\cite{Rodekamp:2024}, analyzed two ensembles of clover-improved $N_f=2+1$ Wilson fermion ensembles simulated with physical values of the light and strange quark masses. The continuum extrapolation was performed using a fit Ansatz that includes linear and quadratic terms in $a$, with Gaussian priors imposed on the fit coefficients of these terms since they only have two lattice spacings. Since these coefficients are centered around zero, their fit resembles that of a constant fit giving the weighted average of their two values.
 \end{itemize}
 Most of these lattice QCD results on the isovector moment are in agreement with our value except the one by RQCD, which is larger as compared to all other lattice QCD determinations. Taking into account that the RQCD computation is done using one gauge ensemble without accounting for possible cutoff effects may account for this tension with the other lattice results that use local operators.
 Our computation for the isoscalar helicity moment and the helicity flavor decomposition is the only one within this framework.

 There are two computations using non-local operators that extract the isovector and connected isoscalar moments. Both computations are performed using a single gauge ensemble, with the first employing a mixed-action setup with HISQ sea and tadpole improved Clover-Wilson valence fermions at $a=0.076~\mathrm{fm}$ and physical pion mass~\cite{Gao:2026wlz}, while the second uses $N_f=2+1+1$ twisted-mass clover-improved fermions at $a=0.093~\text{fm}$ and $m_\pi=260~\mathrm{MeV}$~\cite{Bhattacharya:2024wtg}.
 They both extract moments that are larger as compared to our values in both the isovector and isoscalar channels. For comparison purposes, we also extract the individual up- and down-quark contributions from the reported isoscalar and isovector helicity moments by treating their errors as uncorrelated.   The up-quark contribution reported by both groups is larger than our results, while the down-quark contribution from Ref.~\cite{Bhattacharya:2024wtg} is consistent with ours, and that from Ref.~\cite{Gao:2026wlz}  is smaller by approximately $2\sigma$.

There are several phenomenological extractions~\cite{Cruz-Martinez:2025emo,Borsa:2024mss, Cruz-Martinez:2025emo,Bertone:2024taw}, all of which are consistent with our results.  The NNPDF, BDDSV, and JAM analyses impose $\Delta s = \Delta \bar{s}$ since there are not enough experimental data to constrain any possible asymmetry between $\Delta s$ and $\Delta \bar{s}$. Our values of the strange and charm quark moments, which are consistent with zero, indicate that such an assumption is justified at the level of current errors.  
Compared to phenomenological analyses, the isoscalar and isovector helicity moments from both Refs.~\cite{Gao:2026wlz,Bhattacharya:2024wtg} using non-local operators are larger. However, these results should be regarded as a proof of concept of the new methodology rather than mature lattice results, since a number of systematic effects are not yet controlled. 

\textit{Conclusions.}
We present the first lattice QCD determination of the second moments of the nucleon helicity PDFs, including a full flavor decomposition. The computation uses four $N_f=2+1+1$ twisted-mass ensembles with the quark masses tuned to their physical values, eliminating the need for the chiral extrapolation. We compute both valence and sea quark contributions with the  renormalization carried out non-perturbatively. The results after converting to the $\overline{\rm MS}$ scheme at $\mu=2~\gev$ are $\langle x \rangle_{\Delta u-\Delta d}=0.1874(80)(60)$, and  $\langle x\rangle_{\Delta u+\Delta d} = 0.1187(73)(50)$. 
 Other lattice QCD studies based on local operators are performed only for the isovector combination. They also employed a chiral extrapolation to obtain their final values unlike our results which are obtained directly at the physical pion mass. Nevertheless, lattice QCD results that are chirally and continuum extrapolated are in agreement with our isovector value. 

The flavor decomposition, given in Table~\ref{tab:final_result} and shown in Fig.~\ref{fig:comparison}, is in agreement with phenomenological analyses.  The up quark second helicity moment is positive and larger in absolute value than the down quark one, which is negative, reflecting the net anti-alignment of down-quark helicity with the nucleon spin. The strange- and charm-quark contributions are compatible with zero.

\paragraph{Acknowledgments.}
We would like to thank all members of the Extended Twisted Mass Collaboration for a very enjoyable cooperation. C.A., P.J., S.B., G.K., Y.L. and G.S.  acknowledge partial support from the projects
Baryon8 (POSTDOC/0524/0001), MuonHVP (EXCELLENCE/0524/0017), $\phi$BSM (CULTURE/AWARD-YR/0524\,B/0002), PulseQCD
(EXCELLENCE/0524/0269), DeNuTra (EXCELLENCE/0524/0455), IMAGE-N
(EXCELLENCE/0524/0459), HyperON (VISION ERC-PATH 2/0524/0001),
StrongILA (EXCELLENCE/0524/0001), RobustSigma (EXCELLENCE/0925/0325) and partonWF (VISION ERC/0525/0010)
co-financed by the European Regional Development Fund and the Republic
of Cyprus through the Research and Innovation Foundation within the framework of the Cohesion Policy Programme ``THALIA 2021-2027''.
C.A. is partly supported by the European Union’s HORIZON MSCA Doctoral Networks programme, under Grant Agreement No. 101072344, project AQTIVATE (Advanced computing, QuanTum algorIthms and data-driVen Approaches for science, Technology and Engineering).
We acknowledge the Swiss National Supercomputing Centre (CSCS) access to Alps through the Chronos programme under project ID CH15
and access to the LUMI supercomputer through the Chronos programme under project IDs CH17-CSCS-CYP. 
We gratefully acknowledge CINECA and the EuroHPC Joint Undertaking for granting access to the Leonardo Supercomputer. Computing time on Leonardo Booster was allocated through the Extreme Scale Access Call (grant EHPC-EXT-2024E01-027), and additional GPU resources were provided under the INFN-LQCD123 initiative. We also acknowledge the EuroHPC Joint Undertaking for awarding access to the JUPITER Booster at the J\"ulich Supercomputing Centre through the Extreme Scale Access Call (grants EHPC-EXT-2025E01-091 and EHPC-EXT-2025E02-096). 
The authors gratefully acknowledge the Gauss Centre for Supercomputing e.V. (www.gauss-centre.eu) for funding this project by providing computing time through the John von Neumann Institute for Computing (NIC) on the GCS Supercomputers JUWELS~\cite{JUWELS}, JUWELS Booster~\cite{JUWELS-BOOSTER} and JUPITER Booster at the J\"ulich Supercomputing Centre (JSC).

\bibliography{biblio}
\end{document}